\pdfoutput=1
\documentclass[11pt,a4paper]{article}
\usepackage[margin=2.4cm]{geometry}
\usepackage[T1]{fontenc}
\usepackage{lmodern}
\usepackage{amsmath,amssymb}
\usepackage{booktabs,tabularx,longtable}
\usepackage{enumitem}
\usepackage{xcolor}
\usepackage[hidelinks]{hyperref}
\hypersetup{pdftitle={A Ground-Truth Lab Dataset for Testing How TLS Scanners Report ML-KEM Key Exchange},pdfauthor={Georgios Feretzakis and Alexandros Papaspyridis}}
\usepackage{url}
\newcommand{\code}[1]{\texttt{#1}}
\newcolumntype{Y}{>{\raggedright\arraybackslash}X}
\newcommand{\DataRepo}{\url{https://github.com/securagenai/pqc-tls-benchmark-dataset}}
\newcommand{\DataDOI}{doi:10.5281/zenodo.24372080}

\title{\textbf{A Ground-Truth Lab Dataset for Testing\\ How TLS Scanners Report ML-KEM Key Exchange}}
\author{Georgios Feretzakis\thanks{ORCID 0000-0002-3597-1187} \and Alexandros Papaspyridis\thanks{ORCID 0000-0001-9234-8984}\\[0.3em]
\small securagen.ai, Athens, Greece \quad \texttt{research@securagen.ai}}
\date{\small Version 1.1 --- 3 December 2026}

\begin{document}
\sloppy
\maketitle

\begin{abstract}
Organisations migrating to post-quantum cryptography use TLS scanners to check whether their servers negotiate hybrid or post-quantum key exchange, but the scanners are rarely tested against servers whose behaviour is known. We present a small regression dataset for this purpose. Twelve lab endpoints (nginx with OpenSSL~3.5) are small variations of a few base key-exchange configurations, including a fixed and a pre-fix OpenSSL build with identical configuration; 15 of the 66 endpoint pairs differ in exactly one configuration factor, and multifactor pairs are reported as such. Every behaviour label was confirmed in at least two separate executions by two capture parsers and, where possible, two client implementations, and re-confirmed in two further runs with eleven endpoints upgraded and the pre-fix control unchanged; the six recorded runs contain 1,764 handshakes. We scored four open-source scanners in default invocation (sslscan~2.2.3, testssl.sh~3.2.5, SSLyze~6.1.0, pqaudit~0.2.0) with primary adapters frozen before the primary scored-run output was read, after a disclosed scored pilot, and we captured all 27,387 TCP port 443 connections the scanners made in this primary experiment; in a separate comparison on updated servers, SSLyze~6.3.1 gave the same mapped answers as 6.1.0. On the capability and version questions, sslscan and testssl.sh gave no wrong scored answer; SSLyze~6.x does not test for ML-KEM groups, as its 7.0.0 release notes and prior work indicate, so they were absent from its supported-curves output; no scanner gave a false-positive answer on hybrid or pure ML-KEM support; pqaudit~0.2.0, which trusts only its bundled public roots, could not complete certificate validation against the lab's private certificate authority and therefore produced no scorable answer on the four primary accuracy questions. Under a strict same-connection rule, no claim by the scanners could be linked to the outcome of a defined client offer; this is a property of the rule, not evidence that the tools cannot report negotiated groups. The captured traffic exposed malformed ClientHellos in sslscan (in its TLS~1.3 check, with no observed effect on its scored answers) and in testssl.sh (in its CCS-injection check on TLS~1.3-only endpoints); both were fixed upstream. Rerunning the same lab on sslscan~2.2.4 and on pinned development snapshots of testssl.sh and SSLyze confirmed both ClientHello fixes, and the tested SSLyze snapshot correctly answered the nine strict-policy cells on which SSLyze~6.1.0 and 6.3.1 had omitted ML-KEM groups; pqaudit~0.3.0, with and without its new CA option, gave 18 correct, 2 wrong and 16 abstained answers on the four accuracy questions, plus 12 descriptive-only cells. Data, code and evidence are released for byte-for-byte replay. Several observations reproduce findings of prior work; the dataset is narrower than existing benchmarks and claims no priority.
\end{abstract}


\section{Introduction}

The migration to post-quantum key exchange in TLS is under way. Hybrid groups such as \code{X25519MLKEM768} combine a classical and a post-quantum key agreement in one TLS group \cite{rfc10024}, and pure ML-KEM groups, built on the FIPS~203 key-encapsulation mechanism \cite{fips203}, are specified in an Internet-Draft in the RFC Editor queue \cite{mlkemdraft}. The G7 financial-sector roadmap includes cryptographic inventory among early transition activities \cite{g7ceg}. In practice, much of that inventory evidence for TLS comes from scanners.

A scanner answers a question about a server: which groups does it support? A migrating organisation often also needs another answer: what does a particular client actually obtain? The two can differ: a server may support a hybrid group yet select a classical one for a client whose offer is ordered differently, or force a retry to a classical group. This gap is established. Delgado \cite{delgado2026} separates endpoint capability from session negotiation in a multi-surface framework, and Han \cite{han2026} shows on the same server stack as ours that deployed auditors compute the delivered group but do not expose it in the scalar that automation reads. Scanners have also been compared before on controlled testbeds \cite{dissectls}.

What we add is narrower: a small, carefully verified ground truth on which individual scanners can be regression-tested question by question, with the scanners' TCP port 443 traffic captured, so that each answer can be traced to the raw output and capture of the invocation that produced it and, where the linkage rule allows, to an individual connection. Applying it to four open-source scanners reproduced known limitations and exposed a defect for which our bounded upstream search found no matching earlier report.

\paragraph{Contributions.}
\begin{itemize}[nosep]
  \item A lab of twelve endpoints built as small variations of base key-exchange configurations, with selected one-factor contrasts and a fixed and a pre-fix OpenSSL build with identical configuration (CVE-2026-2673).
  \item Behaviour labels confirmed by two capture parsers and, where possible, two client implementations, in at least two separate executions, and re-confirmed in two further runs, with eleven endpoints upgraded and the pre-fix control unchanged.
  \item A question-level scoring protocol for third-party scanners that separates wrong answers from omissions, answers derived from other answers, and claims that cannot be linked to a defined client offer, under strict and lenient policies and symmetric sensitivity rules.
  \item Capture and per-tool reconciliation of all 27,387 scanner connections to TCP port 443 in the primary experiment. The traffic exposed a malformed ClientHello in sslscan~2.2.3, for which a bounded search found no earlier report; it was fixed upstream in sslscan~2.2.4.
  \item A rerun on newer scanner versions with output mappings frozen before any scored run, which confirmed the upstream fixes and shows the dataset in use as a regression suite.
  \item Full replay: archives, labels, ground truth, scores and the code to verify them byte for byte.
\end{itemize}

\paragraph{Conflict of interest.} The authors are affiliated with securagen.ai, which develops software for the transition to post-quantum cryptography; no securagen.ai software was evaluated. The full statement follows the conclusion.

\section{Background}

\paragraph{Key exchange in TLS~1.3.} A client sends a list of supported groups and key shares for some of them \cite{rfc9846}. If the server selects a group for which the client sent no share, it answers with a HelloRetryRequest (HRR), and the client retries with a share for that group. Which shares a client should send first is itself an open design question \cite{keyshareprediction}, and deployments have used offers with a classical first share and a hybrid group supported, for example Cloudflare's origin connections before its automatic key exchange \cite{cloudflareake}.

\paragraph{Group selection in OpenSSL~3.5.} A server configuration is an ordered list of tuples $\mathcal{T}=(T_1,\dots,T_m)$, written \code{a:b/c:d}. With server preference off (the nginx default) and a client offer with supported groups $G$ and key shares $K\subseteq G$, the server considers the first tuple that intersects the offer,
\[
  k^\ast=\min\{\,k : T_k\cap G\neq\emptyset\,\}.
\]
If $T_{k^\ast}\cap K\neq\emptyset$, it selects a group from $T_{k^\ast}$ for which a share was sent, without retry; otherwise it sends an HRR for a group in $T_{k^\ast}\cap G$. If no tuple intersects the offer, the handshake fails. We use this rule only to state construction hypotheses; every label comes from captured handshakes (Section~\ref{sec:labels}).

\paragraph{CVE-2026-2673.} In affected OpenSSL~3.5 and 3.6 releases, a server configuration that uses the \code{DEFAULT} keyword loses its tuple structure, so the server may complete on a less preferred group from the client's initial key shares, without an HRR, even when a more preferred hybrid group is mutually supported; the fix is in OpenSSL~3.5.6 and 3.6.2 \cite{opensslsecadv}.

\section{Related work}

\paragraph{Scanner evaluation and post-quantum observability.} Delgado \cite{delgado2026} instantiates a multi-surface measurement framework on 29 controlled scenarios with ground truth and compares SSLyze, testssl.sh and probe modes on a 250-target public slice under its execution budget; there, the scanner rows confirmed no hybrid-capable target while dual-probe modes confirmed 70. Han \cite{han2026} measures seven TLS states on nginx~1.30.4 with OpenSSL~3.5.7, and OpenSSH: no gate surface of the deployed auditors moves when post-quantum key agreement is lost; testssl.sh names offered KEMs in a detail field without changing its aggregate scores; in the pure ML-KEM state, none of its 33 simulated clients obtains post-quantum key agreement (Han's Table~9); SSLyze and CryptoLyzer report no ML-KEM, which Han attributes to their older bundled cryptographic libraries; and sslscan~2.2.2 enumerates the groups but offers no aggregate grade. Our capability result does not test Han's client-delivery predicate. DissecTLS \cite{dissectls} compared testssl.sh, SSLyze and other scanners against deliberately altered server configurations in a local testbed, before post-quantum groups. Chung and Vlajic \cite{chung2022} surveyed remote TLS vulnerability scanning tools. Ibrahim et al.\ \cite{ibrahim2026} validate a raw-record detector for hybrid deployments on a three-node testbed and 38 production endpoints, Cho et al.\ \cite{cho2025} analyse quantum-vulnerable TLS through packet inspection, and the CIC-PQC\_OAV dataset \cite{cicpqc} provides 40,010 TLS~1.3 sessions with classical and post-quantum algorithms for rule-based and machine-learning anomaly detection.

\paragraph{Deployment measurements.} Internet-scale studies measure how widely hybrid key exchange is deployed \cite{dubey2026,wickramasinghe2026,loizou2026}. Balaji et al.\ \cite{balaji2026} profile server configuration files instead, noting that network scanners observe only negotiated handshakes. These studies are complementary: they measure deployments in the field, whereas our dataset tests scanners against known behaviour.

\paragraph{Position.} Our dataset is smaller and narrower than \cite{delgado2026} and overlaps in stack and in several observations with \cite{han2026}. Han also freezes output-extraction rules and retains raw tool output. Our specific combination is doubly confirmed labels, question-level scoring of third-party tools under frozen adapters, and captured scanner traffic. A bounded search on 9 November 2026, extended by targeted checks on 15 November 2026, did not find this exact protocol of frozen per-question adapters with replayable scoring; this establishes no priority.

\section{Lab and dataset}\label{sec:lab}

\subsection{Endpoints}
All endpoints run nginx~1.30.4 with a pinned OpenSSL build in Docker on an isolated network, with session caches off and a lab-only certificate authority (Table~\ref{tab:endpoints}). The main servers use OpenSSL~3.5.7; the pre-fix control uses 3.5.5. Of the 66 endpoint pairs, 15 differ in exactly one configuration factor and 51 in more than one; comparisons in this paper are drawn from the one-factor pairs, and multifactor pairs are not presented as one-factor contrasts.

\begin{table}[h]
\centering\small
\begin{tabularx}{\textwidth}{@{}llY@{}}
\toprule
Endpoint & Server groups (TLS versions) & Purpose \\
\midrule
KX-01 & \code{X25519:prime256v1} (1.2+1.3) & Classical baseline \\
KX-02 & \code{X25519MLKEM768:X25519:prime256v1} (1.2+1.3) & Hybrid capable \\
KX-02-t13 & as KX-02 (1.3) & Control for RT-03 \\
KX-03 & \code{X25519/X25519MLKEM768:prime256v1} (1.2+1.3) & Classical tuple first \\
KX-03a & \code{X25519:X25519MLKEM768:prime256v1} (1.2+1.3) & Reordering within one tuple \\
KX-04 & \code{X25519MLKEM768} (1.2+1.3; TLS~1.2 fails) & Hybrid only \\
KX-05 & \code{MLKEM768:X25519:prime256v1} (1.2+1.3) & Pure ML-KEM plus classical groups \\
PV-01 & \code{X25519:prime256v1} (1.2) & TLS~1.2 only \\
RT-01 & \code{X25519MLKEM768/X25519:prime256v1} (1.3) & Retry to hybrid \\
RT-02 & \code{prime256v1/X25519MLKEM768:X25519} (1.3) & Retry to classical \\
RT-03-fixed & \code{DEFAULT}, OpenSSL~3.5.7 (1.3) & Fixed build \\
RT-03-cve & \code{DEFAULT}, OpenSSL~3.5.5 (1.3) & Pre-fix build, same configuration \\
\bottomrule
\end{tabularx}
\caption{Lab endpoints. Two further calibration endpoints (CAL-01, CAL-02) were used to check adapters and are not scored.}
\label{tab:endpoints}
\end{table}

\subsection{Client profiles}
Six offers probe each endpoint: $P_0$ classical; $P_1$ a defined offer with supported groups \code{X25519MLKEM768}, \code{X25519}, \code{secp256r1} and key shares for the first two (a fixed test offer, not a captured or representative browser); $P_2$ hybrid only; $P_3$ hybrid supported but only an X25519 share, a retry probe; $P_4$ pure \code{MLKEM768}; $P_5$ TLS~1.2 only. Clients are OpenSSL \code{s\_client} and Go \code{crypto/tls}; $P_3$ and $P_4$ use OpenSSL only.

\subsection{Label confirmation}\label{sec:labels}
Each handshake $h$ yields an observation $o(h)=(\omega,v,g,\rho)$: outcome, version, group and whether a retry occurred. For each cell $(e,p)$ with implementations $I_p$ and three repetitions, the label $\ell(e,p)=o^\ast$ is accepted only if
\[
  \forall\, i\in I_p,\ \forall\, r\in\{0,1,2\}:\quad \pi_1(h_{i,r})=\pi_2(h_{i,r})=o^\ast \ \text{ and }\ M\bigl(\kappa(h_{i,r}),o^\ast\bigr),
\]
where repetitions are numbered 0 to 2, as in the archived handshake identifiers, $\pi_1$ is our parser, $\pi_2$ is tshark, $\kappa$ is the client's own report, and $M$ holds if the client's normalised report matches $o^\ast$ on outcome, version and group, and on retry when the client reports it. In addition, each handshake's initial ClientHello must conform to the profile, and $o^\ast$ must equal the construction hypothesis. Observations are normalised, so every failed handshake is the tuple $(\text{failed},\varnothing,\varnothing,\varnothing)$. Otherwise the cell receives a named failure status and no label. A complete twelve-endpoint run has $12\cdot 3\cdot(4\cdot2+2\cdot1)=360$ handshakes.

\subsection{Runs}
Two early runs on six endpoints without $P_4$ (162 handshakes each), two runs on all twelve endpoints (360 each) and two currency runs on newer server versions (360 each, Section~\ref{sec:currency}) give 1,764 recorded handshakes. Scoring uses one selected run per cell: the second six-endpoint run for the original endpoints (KX-01, KX-02, PV-01, RT-01 and both RT-03 builds) under $P_0,P_1,P_2,P_3,P_5$, and the second twelve-endpoint run for $P_4$ and for the added endpoints; the other runs repeat these observations. In the first twelve-endpoint run, two cells were confirmed only after a documented client-parser fix and re-normalisation of the archived outputs; the second confirmed all 72 profile cells directly.

\subsection{Server behaviour}
The labels show that a hybrid-capable server can give a $P_1$ client a classical group: KX-03 selects X25519, and RT-02 forces \code{secp256r1} through a retry. Reordering groups within one tuple has no effect with the nginx default (KX-03a behaves as KX-02). The fixed and pre-fix builds with identical configuration differ only under $P_3$: the fixed build retries to the hybrid group, the pre-fix build accepts X25519 without retry. The pre-fix build is indistinguishable from the TLS~1.3 control KX-02-t13 in the normalised observations of all six profiles, so the dataset scores the observable behaviour; the cause cannot be inferred from the behaviour alone.

\section{Scanner evaluation}\label{sec:method}

\subsection{Tools and builds}
We evaluated sslscan~2.2.3, testssl.sh~3.2.5, SSLyze~6.1.0 (and 6.3.1, Section~\ref{sec:currency}) and pqaudit~0.2.0, the crates.io Rust crate from \code{github.com/YasogaN/pqaudit} \cite{sslscan,testssl,sslyze,pqaudit}. They were selected because they are open-source command-line scanners that run inside an isolated lab and are not commercial products of the authors' market. Scanner program code was not changed; build files (Dockerfiles, sslscan's Makefile and trust-store additions) were patched, as documented in the repository. Each tool was built from verified sources with pinned dependencies: sslscan statically linked with OpenSSL~3.5.9 (the latest 3.5 release its build would select on the run date), testssl.sh with its bundled OpenSSL 1.0.2-bad, SSLyze with nassl~5.4.0 (bundled OpenSSL~1.1.1w and 1.0.2e), and pqaudit with rustls and aws-lc-rs. The lab CA was added to each image's system trust store; SSLyze and pqaudit use their own trust stores. Each tool ran in default invocation, three times per endpoint, with its TCP port 443 traffic captured: 144 scored invocations in the primary experiment.

\paragraph{Threat model.} The setting is non-adversarial: neither servers nor scanners try to deceive each other. The question is whether a scanner in default invocation reports the key-exchange behaviour of a cooperating server correctly, and whether its claims can be tied to evidence.

\paragraph{Tools not evaluated.} Online services such as Qualys SSL Labs cannot reach an isolated lab. Han \cite{han2026} reports that the Nmap script \code{ssl-enum-ciphers} \cite{nmapenum} names the group in his tested configurations; it, CryptoLyzer \cite{cryptolyzer} and newer post-quantum-aware open-source scanners such as pqscan \cite{pqscan} and pqcscan \cite{pqcscan} are natural candidates for a later release. Commercial scanners and cryptographic-inventory platforms were not evaluated; their licence terms would need separate review, and platforms in the authors' market would raise a stronger conflict of interest. Nothing here applies to tools that were not evaluated.

\subsection{Questions and scoring}
Frozen adapters map each tool's output to answers for seven questions per endpoint: four capability and version questions (hybrid supported, pure ML-KEM supported, TLS~1.2 handshake succeeds, TLS~1.3 handshake succeeds), where accuracy is assessed, and three coverage questions (outcome for the $P_1$ offer, classical group forced by retry, retry behaviour). Statuses are assigned in a fixed order by frozen execution and evidence-eligibility rules before any comparison with the ground truth. First, an answer is \emph{unlinked} if it is a native statement about negotiation that fails the linkage rule below, and \emph{derived} if it is a retry assessment inferred from other output rather than observed; neither is scored. Second, an omission, a group missing from an inventory that the tool presents, counts as ``no'' under the strict policy and as an \emph{abstention} under the lenient one; a missing answer is an abstention under both. Third, every remaining eligible answer is compared with the ground truth and is \emph{correct} or \emph{wrong}. A not-applicable ground-truth value is not a negative claim: the four coverage cells with that value are retained as derived or abstained according to these rules, not uniformly excluded. Statements marked \emph{descriptive only} are excluded from the correct, wrong and abstained counts; the primary execution rule discards the only such statements (pqaudit's TLS~1.2 subtest) and leaves abstentions.

\paragraph{Linkage.} A claim about the $P_1$ outcome or a classical group forced by retry is linked only if a raw quote from the tool's native output, with client and server socket addresses, identifies exactly one captured connection, that connection has a captured SYN, no reassembly gap and no parse error, and its initial ClientHello equals $P_1$ in three ordered fields: supported groups $(\code{X25519MLKEM768},\code{X25519},\code{secp256r1})$, key shares $(\code{X25519MLKEM768},\code{X25519})$ and supported versions (TLS~1.3). No broader equivalence rule was adopted.

\subsection{Pre-specification and sensitivity}
The primary adapters were frozen at an internal, commit-timestamped pre-specification before any primary scored-run output was read. A scored pilot of 72 invocations had exposed six of the twelve endpoints (KX-01, KX-02, PV-01, RT-01 and both RT-03 builds) and all output formats, and later changes are disclosed. The primary results use adapter version~3.1 with a post-result semantics amendment for pqaudit's TLS~1.2 subtest; it leaves the primary counts unchanged, because version~3.1 already discards those statements, and makes them descriptive only in the completion-based sensitivity analysis. Earlier pilot rescoring and attribution-only corrections are also recorded. This is not an external registration. Under the primary rule, sections completed before a nonzero exit are kept for SSLyze but not for testssl.sh or pqaudit. SSLyze by default checks its results against Mozilla's ``intermediate'' TLS configuration and exits nonzero if the server is not compliant \cite{sslyze}: all 33 completed SSLyze invocations failed this check and exited 1, while the three KX-04 invocations discarded the target during TLS probing and exited 0. After the primary output had been read, we added a completion rule (adapter version~3.2) and two symmetric rules: discarding every nonzero exit, and keeping completed sections for every tool, which reproduces version~3.2.

\section{Results}\label{sec:results}

\subsection{Accuracy}
Table~\ref{tab:results} gives the four accuracy questions (48 cells per tool and policy) under the primary and symmetric rules; the symmetric columns are derived from the archived 84-cell tables. Correct and wrong answers occur only in these questions. Table~\ref{tab:derived} gives the derived and unlinked answers, which are identical under both policies.

\begin{table}[h]
\centering\small
\begin{tabular}{@{}llccc@{}}
\toprule
Scanner & Policy & Primary & Discard nonzero exit & Keep completed sections \\
\midrule
sslscan 2.2.3 & strict & 48/0/0 & 48/0/0 & 48/0/0 \\
 & lenient & 34/0/14 & 34/0/14 & 34/0/14 \\
testssl.sh 3.2.5 & strict & 44/0/4 & 44/0/4 & 48/0/0 \\
 & lenient & 35/0/13 & 35/0/13 & 38/0/10 \\
SSLyze 6.1.0 & strict & 35/9/4 & 0/0/48 & 35/9/4 \\
 & lenient & 22/0/26 & 0/0/48 & 22/0/26 \\
pqaudit 0.2.0 & both & 0/0/48 & 0/0/48 & 0/0/36 (+12 descriptive) \\
\bottomrule
\end{tabular}
\caption{Correct/wrong/abstained on the four accuracy questions. Descriptive-only statements are not counted. SSLyze's zero under ``discard nonzero exit'' reflects its compliance exit code, not failed scans. Under the strict policy, inventory omissions count as negative answers; for SSLyze~6.1.0, whose supported-curves output does not cover ML-KEM groups, this yields both its nine wrong answers and 13 correct negative answers where the queried hybrid or pure ML-KEM group was not supported.}
\label{tab:results}
\end{table}

\begin{table}[h]
\centering\small
\begin{tabular}{@{}lcc@{}}
\toprule
Scanner & Derived & Unlinked \\
\midrule
sslscan 2.2.3 & 13 & 7 \\
testssl.sh 3.2.5 & 13 & 7 \\
SSLyze 6.1.0 & 13 & 10 \\
pqaudit 0.2.0 & 12 & 0 \\
\bottomrule
\end{tabular}
\caption{Derived and unlinked answers out of 84 endpoint/question cells per tool and policy (primary rules; counts are identical under the strict and lenient policies). Neither status is scored: derived answers are retry assessments inferred from other output, so pqaudit~0.2.0 has derived cells but no scored answer in Table~\ref{tab:results}.}
\label{tab:derived}
\end{table}

sslscan made no wrong scored answer on twelve endpoints, and testssl.sh none on the eleven endpoints with retained output (its RT-02 runs ended with a nonzero exit). Both identified \code{MLKEM768} on KX-05 and \code{X25519MLKEM768} on the hybrid endpoints with retained output; on KX-05 the absent hybrid group counts as a negative under the strict policy and as an abstention under the lenient one. No scanner gave a false-positive capability answer for \code{X25519MLKEM768} or \code{MLKEM768} under either policy. SSLyze~6.1.0 did not list ML-KEM groups in its supported-curves output on the eight hybrid endpoints it reached or on the pure ML-KEM endpoint, giving nine wrong answers under the strict policy, all of them inventory omissions, and abstentions under the lenient one. SSLyze~6.x produces this output with its elliptic-curve check; release~7.0.0 replaced that check with a supported-groups check that covers post-quantum and hybrid groups \cite{sslyze700rel}, in line with \cite{han2026}. We therefore read these nine cells as omissions by a version that does not test for these groups, and report this reading alongside the pre-specified strict scores, which are unchanged. Its three runs on the hybrid-only endpoint discarded the target without completing a scan and exited with 0; a draft pull request attributes this to its TLS~1.3 connectivity check using the OpenSSL~1.1.1 client \cite{sslyze737}, and issue \#665, closed as not planned, treats a discarded target as distinct from a failed process \cite{sslyze665}. SSLyze~6.1.0 was released on 4 January 2025 and its documentation does not claim ML-KEM support; a request to add it was open at our 15 November 2026 check \cite{sslyze700}. Version 7.0.0, released on 29 November 2026 after our measurements, adds post-quantum group scanning using OpenSSL~4.0 and was not evaluated \cite{sslyze700rel}. Before that release, the public development branch contained a post-quantum key-exchange plugin and nassl~7 integration \cite{sslyzedev}; Section~\ref{sec:newer} evaluates one pinned commit of that branch. pqaudit~0.2.0 trusts only its bundled public roots and offers no CA override. Its certificate-validating probe reached a ServerHello in all 36 primary invocations (TLS~1.2 with X25519 on PV-01, TLS~1.3 elsewhere), but certificate validation failed on the lab's private CA, so this protocol could not evaluate a completed certificate-validating handshake. Its TLS~1.2 downgrade subtest counts a ServerHello as acceptance without completing the handshake and is reported descriptively in the completion-based sensitivity analysis. Under the lenient policy, the accuracy abstentions comprise 14 inventory omissions for sslscan, and nine inventory omissions plus four discarded RT-02 answers for testssl.sh; testssl.sh's explicit empty KEM inventories on KX-01 and PV-01 remain negative answers.

\subsection{Coverage}
None of the 22,845 initial scanner ClientHellos listed by the frozen parser exactly matched $P_1$'s three ordered offer fields (the other 4,542 connections had no listed initial ClientHello or a parse error), so few or no linked claims were to be expected. Under the linkage rule, no claim by sslscan, testssl.sh or SSLyze could be linked to a connection carrying the $P_1$ offer, and retry answers were only derivable from other answers; pqaudit~0.2.0 produced no scorable answer. All unlinked cells (Table~\ref{tab:derived}) concern the $P_1$ outcome question. They preserve native negotiation or cipher-associated key-exchange observations, such as sslscan's preferred-cipher line naming the group, that could not be tied to a $P_1$ connection; testssl.sh's seven cells come from its cipher output, not its simulated-client results. This is a property of the linkage rule, not evidence that the tools cannot report negotiated groups. A descriptive analysis of the two endpoints KX-03 and RT-02 found 48 connections that matched $P_1$ except for extra trailing groups; where a group was selected, the server chose a classical group on both, through a retry on RT-02.

\subsection{Captured traffic}
The 27,387 captured TCP port 443 connections of the 144 primary invocations reconcile per tool: sslscan 3,144, SSLyze 19,116, testssl.sh 5,019 and pqaudit 108 \cite{dataset}.

\subsection{Malformed ClientHellos in the captured traffic}
\paragraph{sslscan.} In its TLS~1.3 support check, sslscan~2.2.3 writes twelve group identifiers into the \code{supported\_groups} extension while both length fields describe eleven (extension length 24, list length 22; twelve groups need 26 and 24). The last identifier, \code{0x6399} (X25519Kyber768Draft00), therefore falls outside the declared extension boundary and is parsed as the type of the next extension, misaligning the following key-share extension. All 36 sslscan invocations of the primary experiment contain this ClientHello, and tshark reports it as malformed. The twelfth identifier was added in pull request \#342 and first released in 2.2.1. No wrong scored answer was observed; the source has a fallback path to OpenSSL. The upstream fix, commit \code{5b59cf3} of 14 November 2026, changes exactly the two length values (24 to 26 and 22 to 24) and was released the same day in sslscan~2.2.4 \cite{sslscanfix,sslscanrel}. Section~\ref{sec:newer} confirms the fix in the lab.

\paragraph{testssl.sh.} Eighteen testssl.sh connections, one per repetition on the six endpoints where only TLS~1.3 handshakes succeed (KX-02-t13, KX-04, RT-01, RT-02, RT-03-fixed, RT-03-cve), carried the same malformed 153-byte ClientHello, with inconsistent length fields. Offline serialisation of the template of its CCS-injection check with an empty version variable reproduced these bytes exactly; the runtime variable itself was not logged, so the byte-level cause is our reconstruction. A public issue of the testssl.sh project states that TLS~1.3-only hosts receive the CCS-injection check \cite{testssl3222}. The fix for the CCS-injection check was merged on 17 November 2026 \cite{testssl3223}; Section~\ref{sec:newer} confirms it in the lab. On RT-02 testssl.sh also printed resumption warnings whose cause we have not established.

\section{Version currency}\label{sec:currency}

Some pinned components were not the latest releases at run time. An additional image with OpenSSL~3.5.9 and nginx~1.30.6 replaced the 3.5.7 build on eleven endpoints (the pre-fix control kept nginx~1.30.4 with OpenSSL~3.5.5); two further runs confirmed all 72 results with identical observations. SSLyze~6.3.1 on these servers (36 invocations, with its own adapter record prepared after the primary results) gave the same mapped answers and statuses as 6.1.0 on the original servers, in a comparison that spans both a scanner and a server upgrade; sslscan, testssl.sh and pqaudit (108 invocations) gave answers identical to their primary results.

\section{Newer scanner versions}\label{sec:newer}

After the primary results, we reran the lab on the newest available code of the three tools that produced scored answers: sslscan~2.2.4 (release, commit \code{ff6763d}); testssl.sh~3.3dev at commit \code{3edc351} (17 November 2026), which contains the CCS-injection fix \cite{testssl3223}; and SSLyze's development branch at commit \code{5401672} with nassl~7.0.0 \cite{sslyzedev}, which still declares version 6.3.1 and is not the 7.0.0 release. pqaudit~0.3.0, released on 20 November 2026, was evaluated separately (see below). Each tool was built with the recipe and trust-store procedure of its primary build; only source and dependency pins changed. New output mappings for the same seven questions, with the same statuses and rules, were written using only the two calibration endpoints and frozen in a commit-timestamped pre-specification before the first scored run. For sslscan, testssl.sh and SSLyze, we used the retained primary server images (nginx~1.30.4 with OpenSSL~3.5.7, and 3.5.5 for the pre-fix control), with three default invocations per endpoint and traffic capture in all 108 invocations. The separate pqaudit evaluation used the same server images for 36 default and 36 CA-file invocations. No answer varied across repetitions, and no tool needed a non-default option to reach its post-quantum group check. Table~\ref{tab:newer} gives the results, which apply only to the pinned commits; development branches change.

\begin{table}[h]
\centering\small
\begin{tabular}{@{}lcccc@{}}
\toprule
 & \multicolumn{2}{c}{Primary} & \multicolumn{2}{c}{Keep completed sections} \\
\cmidrule(lr){2-3}\cmidrule(lr){4-5}
Version & Strict & Lenient & Strict & Lenient \\
\midrule
sslscan 2.2.4 & 48/0/0 & 34/0/14 & 48/0/0 & 34/0/14 \\
testssl.sh 3.3dev@3edc351 & 0/0/48 & 0/0/48 & 48/0/0 & 38/0/10 \\
SSLyze dev@5401672 & 44/0/4 & 44/0/4 & 44/0/4 & 44/0/4 \\
pqaudit 0.3.0 (both setups) & 18/2/16 & 18/2/16 & 18/2/16 & 18/2/16 \\
\bottomrule
\end{tabular}
\caption{Correct/wrong/abstained on the four accuracy questions for the newer versions (48 cells per policy). For pqaudit~0.3.0 the remaining 12 cells are descriptive-only observations of its TLS~1.2 downgrade subtest; both configurations give identical counts.}
\label{tab:newer}
\end{table}

\paragraph{Fixes confirmed.} All 36 sslscan~2.2.4 TLS~1.3 probes carry a twelve-group \code{supported\_groups} extension with consistent lengths (26 and 24), and its scored answers are unchanged. testssl.sh~3.3dev skips its CCS-injection check on the six endpoints where only TLS~1.3 handshakes succeed, so the 18 malformed ClientHellos no longer occur; elsewhere the check's ClientHello carries a valid version field. On RT-02 the resumption warnings no longer appear.

\paragraph{SSLyze.} With nassl~7, SSLyze's default scan includes a supported-groups check, and all nine strict-policy disagreements of SSLyze~6.1.0 become correct. On the hybrid-only endpoint KX-04 the target is still discarded with exit code~0, so its four cells remain without answer.

\paragraph{testssl.sh exit status.} All 36 testssl.sh~3.3dev reports reached their normal end, but every run ended with a nonzero exit code (1, 7 or 11). In both tested versions, testssl.sh adds the return values of individual checks; a nonzero total can signal failed, skipped or ambiguous checks, and its value need not equal the number of affected checks. The archived output and the pinned source account for these exits through checks outside key exchange: connections to TCP port 80, made by a default Opossum check that 3.2.5 does not have and refused because the lab endpoints do not serve that port, occurred in 33 invocations; some HTTPS header and BREACH checks failed, for reasons that remain partly undetermined; and at KX-04 the scanner could not identify an HTTP service and skipped the BREACH check. The exit code 2 of testssl.sh~3.2.5 on RT-02 matches its two inconclusive resumption checks. The pre-specified primary rule discards testssl.sh output after any nonzero exit; it was not changed after the results were known. The primary view therefore shows no scored answer, while counting the completed sections gives the same result as for 3.2.5 and no wrong answer.

\paragraph{pqaudit~0.3.0.} pqaudit~0.3.0, released on 20 November 2026, adds a documented \code{-{}-ca-file} option and revised downgrade handling \cite{pqaudit030}. We ran it in default invocation and, as a separately labelled secondary configuration frozen with the mappings before the scored runs, with \code{-{}-ca-file} supplying the lab CA, the equivalent of the system-store addition used for the other tools; the \code{-{}-insecure} option was not used. In default invocation, version 0.3.0 reports the negotiated group and records the certificate validation failure; with the lab CA the failure finding disappears. Both configurations give 18 correct, 2 wrong and 16 abstained answers on the four accuracy questions under both policies and all three exit rules, with 12 descriptive-only observations; no answer varied across repetitions. The two wrong answers concern hybrid support on KX-03 and RT-02: both servers support X25519MLKEM768 but selected a classical group for pqaudit's offer, and the scanner reported a classical-only finding, which the frozen mapping reads as a negative capability claim. This is the gap between server capability and client outcome described in the introduction, seen from a scanner. pqaudit~0.4.0, released on 22 November 2026, adds a separate probe offering only post-quantum groups and reports a server that supports such a group but selects a classical group for the default offer as a distinct finding rather than as classical-only \cite{pqaudit040}; we have not evaluated 0.4.0. The lab produced no TLS~1.3 ServerHello or HelloRetryRequest on the TLS~1.2-only downgrade probe, so the revised handling of those cases rests on the pinned source, not on observation.

\section{Threats to validity}

\begin{itemize}[nosep]
  \item \emph{Scope.} Twelve endpoints, one server stack (nginx with OpenSSL~3.5), one hybrid and one pure ML-KEM group, key exchange only, four tools in default invocation in the primary experiment.
  \item \emph{Single-client and same-library evidence.} $P_3$ and $P_4$, including the pure ML-KEM result, rest on one client implementation, the OpenSSL client, which shares a code base with the servers.
  \item \emph{Pre-specification.} Internal and commit-timestamped, after a scored pilot that exposed six endpoints and all output formats; a semantics amendment that leaves primary counts unchanged, the completion rule and the symmetric rules were added after the primary output had been read. Repository timestamps record the order of events but do not independently prove first exposure.
  \item \emph{Corrections after results.} A client-parser correction of curve names resolved two cells (RT-02 under $P_0$ and $P_1$) in the first twelve-endpoint run; a separate re-normalisation corrected 24 client diagnostics in the first six-endpoint run without changing any label or status. Original records and correction provenance are retained.
  \item \emph{Builds.} Pinned environments with the lab CA added; behaviour-neutrality is not claimed.
  \item \emph{Implementation and review.} The adapters and scoring code were implemented with AI coding assistance under the authors' direction and are verified by tests and offline replay; the work has had no independent expert review, and no third party has rebuilt the lab.
  \item \emph{Versions.} The newer-version analysis (Section~\ref{sec:newer}) includes single pinned commits of development branches and was run after the primary results were known; the changelog of testssl.sh's 3.3dev branch lists further post-quantum features \cite{testsslchangelog}; SSLyze~7.0.0, released on 29 November 2026, and pqaudit~0.4.0 were not evaluated.
\end{itemize}

\section{Ethics and responsible disclosure}

All measurements were made in an isolated lab against servers we operated; no third-party system was scanned, and the paper contains no exploitation content. The archived evidence includes disposable TLS certificates, keys and session material from the documented lab and from early sandbox tests. Retained provenance identifies no non-lab service for this material; our audits of the archives are bounded checks and do not establish the universal absence of sensitive content.

Before publication, we reported our observations to the maintainers of the four tools.

\section{Availability}

The dataset, code and documentation (dataset version v1.0.0) are available at \DataRepo{} and archived at \DataDOI{}. Code is released under Apache-2.0 and data under CC~BY~4.0; third-party tool outputs and build patches keep their own licences. The source package ships the code, documentation and archive catalogues; the evidence is a separate download of fifteen archives from the Zenodo record: thirteen original archives and two supplementary archives, \code{newer-versions-20261118-v3.tar.gz} and \code{pqaudit-030-supplement.tar.gz}, which can share one source directory. Replay requires Python~3.11 or later and tshark: \code{make fetch-evidence SOURCE=<dir>}, \code{make replay} and \code{make release-check} re-derive labels, ground truth and scores byte for byte, and \code{make replay-newer SOURCE=<dir> OUT=<dir>} does the same for the two supplementary analyses.

\section{Conclusion}

Scanners describe what a server supports; migrating organisations also need to know what their clients obtain. Prior work has shown that the two differ and that the aggregate indicators of deployed tools may not expose the second. A small, verified lab with captured scanner traffic lets individual tools be tested against known behaviour, question by question, and makes every answer traceable to its raw output and capture. Applied to four open-source scanners, it reproduced known limitations and exposed malformed ClientHellos in two widely used scanners, both since fixed upstream; a later pqaudit release added a CA option. Rerunning the same lab on the newer versions confirmed both fixes, which is the regression use the dataset is intended for. We hope the dataset serves as a regression suite for scanner developers and as a reference for evidence quality in post-quantum readiness assessments.

\section*{Acknowledgements}
We thank the maintainers of sslscan (\url{https://github.com/rbsec/sslscan}), SSLyze (\url{https://github.com/nabla-c0d3/sslyze}), testssl.sh (\url{https://github.com/testssl/testssl.sh}) and pqaudit (\url{https://github.com/YasogaN/pqaudit}) for developing and maintaining these open-source tools.

\section*{Conflict of interest}\label{sec:coi}
The authors are affiliated with securagen.ai, which develops SecuraPQC, a software product for managing evidence in the transition to post-quantum cryptography; its roadmap includes importing results from third-party TLS scanners. This interest influenced the inclusion of the questions on client outcome and retry behaviour. No securagen.ai software was evaluated, and any future evaluation of such software on this benchmark will be pre-specified and reported separately.

\section*{Use of AI tools}
AI-assisted tools (OpenAI Codex and Anthropic Claude) were used under the authors' direction to support code implementation, testing and editing of the manuscript. Behaviour labels were derived from packet captures and checked against client reports, and scores were computed from the archived scanner outputs with the documented rules, so all results can be re-derived offline from the published evidence. The authors verified the implementations, citations and findings and take full responsibility for the content of the paper.

\end{document}